\documentclass[onecolumn, ,amssym
b, amsmath, nofootinbib,tightenlines, nobibnotes, aps,
prl,epsfig]{revtex4}
\usepackage{graphicx}
\usepackage{dcolumn}
\usepackage{bm}
\usepackage{amssymb}
\usepackage{epsfig}
\usepackage{color}

\newcommand{\ba}{\begin{eqnarray}}
\newcommand{\ea}{\end{eqnarray}}
\newcommand{\be}{\begin{equation}}
\newcommand{\ee}{\end{equation}}
\newcommand{\bdisplay}{\begin{displaymath}}
\newcommand{\edisplay}{\end{displaymath}}

\begin{document}
\preprint{APS/123-QED}
\title{
Longitudinal Fragmentation Functions of Fully Heavy Tetraquark Systems at High-Energy Colliders
 }

\author{G.R. Boroun}%
 \email{ boroun@razi.ac.ir }
\affiliation{ Physics Department, Razi University, Kermanshah
67149, Iran}

\author{Phuoc Ha }
\altaffiliation{pdha@towson.edu}
\affiliation{Department of Physics, Astronomy and Geosciences, Towson University, Towson, MD 21252}
\date{\today}


\date{\today}
\begin{abstract}
We investigate the longitudinal fragmentation functions (LFFs) for the inclusive production of fully charmed and fully bottomed tetraquark states through gluon fragmentation, $g\to T_{4Q}(J^{PC})$, in the scalar ($0^{++}$) and tensor ($2^{++}$) channels. Starting from the initial-scale gluon fragmentation functions within the TQ4Q1.0 and TQ4Q2.0 frameworks, we solve the Dokshitzer–Gribov–Lipatov–Altarelli–Parisi (DGLAP) evolution equations analytically using the Laplace-transform technique. The longitudinal fragmentation functions are evaluated at leading order (LO) and next-to-leading order (NLO), with the scale choice $\mu^2=\mu_0^2+Q^2$, where $\mu_0=4m_Q$. We investigate their dependence on the momentum fraction $x$, the evolution scale $Q^2$, and the center-of-mass energy. Our results show that the LFFs increase as $x$ decreases, with larger contributions in the tensor channel than in the scalar channel. Moreover, fully charmed tetraquarks exhibit larger LFFs than their fully bottomed counterparts. Finally, we present predictions for these fragmentation functions at the LHC ($\sqrt{s}=14$ TeV) and the Future Circular Collider (FCC, $\sqrt{s}=100$ TeV).

\end{abstract}

\maketitle
\subsection{1. Introduction}

Fragmentation functions (FFs) are dimensionless nonperturbative functions that
describe the production of identified hadrons in the final state in
$e^{+}e^{-}$ annihilation,
\begin{eqnarray}\label{FFS_eq}
F^{H}(x,s)=\frac{1}{\sigma_{\mathrm{tot}}}\frac{d\sigma}{dx}(e^{+}e^{-}{\rightarrow}HX),
\end{eqnarray}
where $x=2E_{H}/\sqrt{s}$ is the scaled hadron energy. Here  $F^{H}(x,s)$ is the total FF at the center-of-mass (COM) energy $\sqrt{s}$.
The total fragmentation function can be factorized into perturbatively calculable coefficient functions, $C_{i}$ , and nonperturbative fragmentation
functions, $D_{i}^{H}(x,s)$, as
\begin{eqnarray}\label{FFD_eq}
F^{H}(x,s)=\sum_{i}\int_{x}^{1}\frac{dz}{z}C_{i}(s;z,\alpha_{s})D_{i}^{H}(x/z,s).
\end{eqnarray}
Since hadronization is a nonperturbative QCD process, the fragmentation functions  $D_{i}^{H}$ cannot be calculated directly within perturbation
theory \cite{Ellis}. Their scale dependence is governed by the DGLAP evolution equations,  which, when the scale is increased from $Q^2$ to
$Q^2+dQ^2$, take the following form
\begin{eqnarray}\label{EvolFF_eq}
\frac{{\partial}D_{i}^{H}(x,Q^2)}{{\partial}{\ln}Q^2}=\sum_{j}P_{ji}(x,\alpha_{s}){\otimes}D_{j}^{H}(x,Q^2).
\end{eqnarray}
The symbol $\otimes$ indicates convolution over the variable $x$
by the usual form, $f(x){\otimes}g(x)=\int_{x}^{1}
\frac{dz}{z}f(z,\alpha_{s})g(x/z)$ and  the splitting functions admit the perturbative expansion of the form \cite{SP}
\begin{eqnarray}\label{SF_eq}
P_{ji}(x,\alpha_{s})=\sum_{n=1}\left(\frac{\alpha_{s}}{4\pi}\right)^{n}
P_{ji}^{(n)}(x)=\sum_{n=1} \left(a_{s}\right)^{n} P^{(n)}_{ji}(x).
\end{eqnarray}
Here we denote $a_s = \alpha_{s}/4\pi$.\\
The differential cross section can be decomposed into transverse, longitudinal, and asymmetric contributions according to the angular distribution of
 the observed hadron \cite{NW, AMN}, as
\begin{eqnarray}\label{DSFL_eq}
\frac{d^{2}\sigma}{{dx}d\cos{\theta}}=\frac{3}{8}(1+\cos^{2}{\theta})\frac{d\sigma_{T}}{{dx}}
+\frac{3}{4}\sin^{2}{\theta}\frac{d\sigma_{L}}{{dx}} +
\frac{3}{4}(\cos{\theta})\frac{d\sigma_{A}}{{dx}},
\end{eqnarray}
where $x$ is the energy fraction and  $\theta$ is the angle between the observed hadron and the incoming electron beam.\\
The transverse, longitudinal, and asymmetric fragmentation functions are related to the corresponding cross sections and are analogous to
 the deep-inelastic structure functions measured in lepton-hadron scattering with spacelike momentum transfer, $(q^2=Q^2>0)$,
\begin{eqnarray}\label{DF2LA_eq}
\frac{d\sigma_{k}}{{dx}}=\sigma_{k}^{(0)}(Q^2)F_{k}(x,Q^2),
\end{eqnarray}
where $\sigma_{k}^{(0)}(Q^2)$ stands for the pointlike
annihilation cross section and
$\sigma_{\mathrm{tot}}(Q^2)=\sigma_{T}(Q^2)+\sigma_{L}(Q^2)$.
The fragmentation functions $F_T$ and $F_L$ correspond to the contributions from transversely and longitudinally polarized virtual bosons, respectively.
The asymmetric fragmentation function $F_A$ arises from the parity-violating interference between photon and $Z^0$ exchange. After integration over the
production angle, the total fragmentation function is given by
\begin{eqnarray}\label{Ftotal_eq}
F(x,Q^2)=F_{T}(x,Q^2)+F_{L}(x,Q^2).
\end{eqnarray}
Within the QCD-improved parton model, the transverse and longitudinal fragmentation functions, $F_{k}(x,Q^2)$ with $k=2,L$ , are expressed as
\begin{eqnarray}\label{Fk_eq}
F_{k}(x,Q^2)=\int_{x}^{1}\frac{dz}{z}\bigg[D_{q}\bigg(\frac{x}{z},Q^2\bigg)C_{k,q}\bigg(z,\frac{Q^2}{\mu^2}\bigg)
+D_{g}\bigg(\frac{x}{z},Q^2\bigg)C_{k,g}\bigg(z,\frac{Q^2}{\mu^2}\bigg)
 \bigg]
\end{eqnarray}
where $D_q$ and $D_g$ denote the light-quark and gluon fragmentation
functions \cite{NW}, repectively, $C_{k,q}$ and $C_{k,g}$ are the corresponding coefficient functions \cite{Rijken}, and the factorization
and renormalization scales are taken to be equal.\\
The ALEPH \cite{ALEPH} and OPAL \cite{OPAL} Collaborations measured the longitudinal fragmentation function (LFF) in $e^{+}e^{-}$
 annihilation. At large $x$, the longitudinal fragmentation function is dominated by quark fragmentation, whereas the gluon contribution
 becomes increasingly important at small $x$. Exploiting this feature, OPAL extracted the gluon fragmentation function (GFF) through
\begin{eqnarray}\label{LFF_eq}
F_{Lg}(x,Q^2){\equiv}F_{L}(x,Q^2)-\int_{x}^{1}\frac{dz}{z}D_{q}\bigg(\frac{x}{z},Q^2\bigg)C_{L,q}\bigg(z,\frac{Q^2}{\mu^2}\bigg)
=\int_{x}^{1}\frac{dz}{z}D_{g}\bigg(\frac{x}{z},Q^2\bigg)C_{L,g}\bigg(z,\frac{Q^2}{\mu^2}\bigg),
\end{eqnarray}
where
\begin{eqnarray}\label{LFFx_eq}
F_{LG}(x,Q^2){\equiv}xF_{Lg}(x,Q^2)=\int_{x}^{1}\frac{dz}{z}\frac{x}{z}C_{L,g}\bigg(\frac{x}{z},\frac{Q^2}{\mu^2}\bigg)zD_{g}\bigg(z,Q^2\bigg),
\end{eqnarray}
which defines the longitudinal fraction of the total cross
section\footnote{The longitudinal to total
 cross-section ratio is determined to be \cite{Ellis, Rijken, OPAL}
$$\frac{\sigma_{L}}{\sigma_{\mathrm{tot}}}=\frac{\alpha_{s}}{\pi}+\left(\frac{601}{40}-\frac{6}{5}\zeta(3)-\frac{37}{36}n_{f}\right)
\left(\frac{\alpha_{s}}{\pi}\right)^2+\mathcal{O}(\alpha_{s}^{2})\simeq
\frac{\alpha_{s}}{\pi}+\left(13.583-1.028n_{f}\right)
\left(\frac{\alpha_{s}}{\pi}\right)^2. $$ } through
\begin{eqnarray}\label{SigmaL_eq}
\frac{1}{2}\int_{0}^{1}{dx}xF_{Lg}(x,Q^2){\equiv}\frac{1}{2}\int_{0}^{1}{dx}F_{LG}(x,Q^2)=\frac{\sigma_{Lg}}{\sigma_{\mathrm{tot}}}
\end{eqnarray}
as
\begin{eqnarray}\label{SigmaTotal_eq}
\frac{1}{2}\int_{0}^{1}{dx}xF(x,Q^2)=1,
\end{eqnarray}
which corresponds to the energy sum rule for the total fragmentation
 function obtained by summing over all hadron species.\\
The rapid progress in experimental facilities, together with
increasingly precise measurements of fully heavy tetraquark
candidates, is expected to significantly improve our understanding
of gluon fragmentation as a dominant production mechanism for
exotic hadrons. In particular, the longitudinal component of the
production cross section provides a complementary probe of the
underlying gluon dynamics and hadronization mechanism. Motivated
by these developments, the present work investigates the
longitudinal fragmentation contribution to fully heavy tetraquark
production using the initial-scale gluon fragmentation functions.
The analysis is performed at both leading order (LO) and
next-to-leading order (NLO) for the fragmentation process $(g
\rightarrow T_{nQ})$, where the DGLAP evolution equations are
solved analytically using the Laplace-transform technique. This
approach provides an efficient framework for studying the scale
evolution of fragmentation functions and their impact on the
longitudinal fragmentation
function in high-energy scattering processes. In particular, we extract the LFF from the GFF evolution equation at the initial scale $\mu_{0}^{2}$.\\
The remainder of this paper is organized as follows. In Sec.~II, we review fully heavy tetraquark production through the fragmentation processes
 $g \rightarrow T_{nQ}$. In Sec.~III, we present the Laplace-transform formalism and derive analytical solutions for the LFF at LO and NLO at
 the initial scale $\mu_{0}^{2}$. Numerical results and comparisons with existing LFFs for the process $g \rightarrow T_{nQ}$ are presented
 in Sec.~IV. Finally, our conclusions are given in Sec.~V. Appendix~A contains the explicit expressions for the initial fragmentation functions
 used throughout this analysis. Appendix~B presents the splitting functions $P_{gg}$ at LO and NLO. Appendix~C presents the longitudinal coefficient functions at $\mathcal{O}(\alpha_s^2)$ in the $\overline{\mathrm{MS}}$ scheme.\\

\subsection{2. Exotic Tetraquarks}

Within the QCD factorization framework, the fragmentation of
quarks or gluons into hadrons can be extracted from isolated quark
and gluon jets in three-jet events produced in (Z)-boson decays.
The corresponding fragmentation functions evolve from an initial
factorization scale according to the DGLAP evolution equations and
enter the factorized expression for inclusive hadron production in
processes of the form $A+B\rightarrow H+\mathrm{Jet}+X$. The
perturbative short-distance dynamics are encoded in calculable
short-distance coefficients (SDCs), whereas the nonperturbative
hadronization effects are described by long-distance matrix
elements (LDMEs) within the nonrelativistic QCD (NRQCD) factorization formalism. For
gluon fragmentation into heavy quarkonium, the fragmentation
function is expressed as an expansion in the relative velocity of
the heavy quark pair, whereas the SDCs describe the perturbative
transition and the LDMEs parameterize the nonperturbative
formation of the physical hadron \cite{R11}.

In Ref.\cite{R1}, the authors calculated the FF
$D_{g{\rightarrow}\eta_{c}}(z,2m_{c})$ for  gluon fragmentation into
the $^{1}S_{0}$ charmonium state $\eta_{c}$ at leading order in
$\alpha_{s}(2m_{c})$.  In the Feynman gauge, the FF for the process
$g^{*}{\rightarrow}\eta_{c}g$ at the initial scale is given by
\begin{eqnarray}\label{FFR1_eq}
D_{g{\rightarrow}\eta_{c}}(z,2m_{c})=\frac{1}{24\pi}\alpha_{s}(2m_{c})^{2}\frac{|R(0)|^{2}}{m_{c}^{3}}[3z-2z^2+2(1-z){\ln}(1-z)].
 \end{eqnarray}
Here,  the $S$-wave function at the origin, $R(0)$, is determined from the electronic width of the $\psi$
meson to be $|R(0)|^2 = (0.8~\mathrm{GeV})^3$ with
$\alpha_{s}(2m_{c})=0.26$ and $m_{c}=1.5~\mathrm{GeV}$.

In Ref.\cite{R11}, the FF for the gluon fragmenting into the
pseudoscalar quarkonium, including relativistic
corrections to the $g{\rightarrow}\eta_{c}$ FF within the
effective-field-theory approach, is expanded in powers of the
characteristic heavy-quark velocity $v_{Q}$  as
\begin{eqnarray}\label{FFR11_eq}
D_{g{\rightarrow}\eta_{i}}(z)=d^{(0)}(z)<\mathcal{O}_{1}^{\eta_{i}}>+d^{(2)}(z)\frac{<\mathcal{P}_{1}^{\eta_{i}}>}{m^2}
+\mathcal{O}(v_{Q}^3),~~i=c,b.
\end{eqnarray}
Here, $d^{(0)}(z)$ and $d^{(2)}(z)$ are the corresponding
short-distance coefficient functions, while $\mathcal{O}_{1}^{\eta_{i}}$
and $\mathcal{P}_{1}^{\eta_{i}}$ are color-singlet NRQCD production operators. For the pseudoscalar quarkonium
$\eta_{c}$, we have
\begin{eqnarray}\label{FFR11C_eq}
\mathcal{O}_{1}^{\eta_{c}}=2N_{c},~~~
\mathcal{P}_{1}^{\eta_{c}}=2N_{c}(E^2-m^2),
\end{eqnarray}
where $N_{c}=3$. The corresponding short-distance coefficient
functions, accurate through order-$v_{Q}^2$, are defined at the LO
approximation as
\begin{eqnarray}\label{FFR11d_eq}
d^{(0)}(z)=\frac{\alpha_{s}^2}{4N_{c}^2m^3}[3z-2z^2+2(1-z){\ln}(1-z)],~~~
d^{(2)}(z)=-\frac{11}{6}d^{(0)}(z).
\end{eqnarray}
Additionally, Ref.\cite{R11} presented a modified
$g{\rightarrow}\eta_{c}$ FF
derived from the inclusive $\eta_{c}$ production process $h{\rightarrow}g^{*}g{\rightarrow}\eta_{c}+gg$.

Recent theoretical studies have examined the inclusive
production of fully heavy tetraquark states in high-energy proton
collisions within the QCD factorization framework \cite{R21, R22,
R23, R24, R25}. The observation of exotic hadronic states has
 broadened our understanding of  possible multiquark configurations beyond the conventional quark
model. Interest in exotic multiquark hadrons has increased since the discovery of the $X(3872)$  by the
Belle Collaboration in 2003 \cite{Belle}. Since its discovery, several theoretical interpretations have been
proposed to explain its internal structure. Among them, the
compact diquark-antidiquark model describes the state as a tightly
bound four-quark configuration extending the conventional meson
picture. Alternatively, the $X(3872)$ has been interpreted as a
weakly bound hadronic molecule composed of two charmed mesons.
Another attractive scenario considers the state as a compact
charmonium core surrounded by a cloud of light mesons, representing
an intermediate picture between compact and molecular
configurations \cite{R24, R25}.  Since then, an increasing number
of tetraquark and pentaquark candidates have been reported,
motivating a fundamental reassessment of the mechanisms governing
color confinement and hadronization in Quantum Chromodynamics
(QCD) \cite{PDG}. These discoveries have stimulated extensive
theoretical efforts to understanding the spectroscopy,
internal dynamics, and production mechanisms of multiquark hadrons
\cite{Azizi}. Furthermore, the exploration of exotic hadrons has
become one of the primary physics objectives of next-generation
high-energy facilities, including the Future Circular Collider
(FCC) and the Electron-Ion Collider (EIC) \cite{LHeC}.

 More recently, the LHCb
Collaboration reported a narrow enhancement in the $J/\psi$-pair
 invariant-mass spectrum around $6.9~\mathrm{GeV}/c^2$,
identified as the $X(6900)$, in the mass interval
$6.2-7.4~\mathrm{GeV}/c^2$ \cite{LHCb}. This resonance has been
widely interpreted as a strong candidate for a fully charmed
multiquark state, although its internal structure remains under
investigation. In the constituent-quark picture, the lowest Fock
component of a fully charmed tetraquark is described by the
configuration $|cc\overline{c}\overline{c}>$. At sufficiently
large transverse momentum, the production mechanism is
expected to be dominated by the fragmentation of a high-energy parton
rather than by direct short-distance production. In particular,
gluon fragmentation provides the dominant contribution to $T_{2c}$
and $T_{4c}$ production when the transverse momentum exceeds
approximately ${\lesssim}10~\mathrm{GeV}$ and $20~\mathrm{GeV}$,
respectively \cite{Feng}.

The fully charmed tetraquark is predicted to have the quantum
numbers $J^{PC}=0^{++}$ for the ground state and $J^{PC}=2^{++}$
for the excited state. In Ref. \cite{R22}, the initial-scale
fragmentation functions for fully charmed tetraquarks in the scalar
and tensor channels were obtained within the TQ4Q1.0 framework. These
fragmentation functions describe the production of $(T_{4c})$
states from both charm-quark and gluon fragmentation
and were derived using NRQCD, potential
quark models, and spin-dependent interactions. Their scale
evolution was subsequently studied through the
Dokshitzer--Gribov--Lipatov--Altarelli--Parisi (DGLAP) evolution
equations within the variable-flavor-number scheme (VFNS). This
framwork was later extended in the TQ4Q2.0 formalism, where
fragmentation functions for all heavy-quark species into scalar
($J^{PC}=0^{++}$), axial vector ($1^{+-}$), and tensor ($2^{++}$)
$S$-wave fully heavy tetraquarks were systematically derived for
high-energy hadronic collisions \cite{R24, R26}. The
$g{\rightarrow}T_{4Q}(1^{+-})$ fragmentation channel is suppressed
at LO due to the Landau-Yang selection rule \cite{R26}.

 This
formalism has recently been generalized to fully heavy
tetraquarks, where the gluon fragmentation function into a
color-singlet $S$-wave $(T_{4c})$ state is factorized into
perturbatively calculable SDCs and tetraquark-specific
LDMEs that encode the color and spin structure of the
hadronization process \cite{R22,R24}. An alternative production mechanism for the
ground states of fully heavy tetraquarks has recently been
proposed within the compact diquark-antidiquark model, in which
tetraquarks are treated as tightly bound compact states rather
than loosely bound hadronic molecules \cite{Moos}. This
complementary picture further emphasizes the importance of
understanding fragmentation mechanisms and provides additional
motivation for the present investigation. Analogous fragmentation functions have also been obtained
for fully bottom tetraquarks $(T_{4b})$, with the principal
difference arising from the corresponding color configurations and
LDMEs appropriate for bottom-quark systems \cite{R23, R26}.

Initial-scale gluon fragmentation functions for fully heavy
tetraquark states with quantum numbers $J^{PC}=0^{++}$(scaler),
and $2^{++}$(tensor) have recently been derived within the NRQCD
factorization framework in Refs. \cite{R22,R23,R24,R25}. For
tetraquark systems, the LDME factorizes  are factorized into the
product of matrix elements between the vacuum and the lowest Fock
state $|Q\overline{Q}>$ under the vacuum saturation approximation
(VSA) \cite{VSA1, VSA2}. In this approximation, the intermediate
states other than the vacuum are suppressed by powers of the
relative velocity $v_{Q}$, such that
\begin{eqnarray}\label{VSA_eq}
\left<0|\chi^{\dag}\Pi_{n} \psi
\mathcal{P}_{Q}\psi^{\dag}\Pi'_{n}\chi
|0\right>{\simeq}\left<0|\chi^{\dag}\Pi_{n} \psi
|Q\right>\left<Q|\psi^{\dag}\Pi'_{n}\chi |0\right>,
\end{eqnarray}
where $\Pi_{n}$ and $\Pi'_{n}$ are spin-color projectors for the
relevant NRQCD state, while $\mathcal{P}_{Q}$ denotes the projector
onto the physical  quarkonium state $Q$. The fields $\chi$ and
$\psi$ are nonrelativistic Pauli fields that annihilate a heavy
antiquark and create a heavy quark, respectively. The corresponding gluon fragmentation functions were derived in
Ref.~\cite{R22} within the VFNS,
where only the leading contributions in the heavy-quark relative
velocity are retained. At the initial factorization scale
$\mu_{0}=4m_{c}$, the fragmentation function can be written as
\begin{eqnarray}\label{SDC_eq}
D_g^{T_{4c}(J^{PC})}(z,4m_c) =\frac{1}{m_c^9} \sum_{[n]}
\mathcal{D}_g^{(J^{PC})}(z,[n]) \left<
\mathcal{O}^{T_{4c}(J^{PC})}([n]) \right>,
\end{eqnarray}
where $m_c=1.5~\mathrm{GeV}$. The perturbatively calculable SDCs,
$\mathcal{D}_g^{(J^{PC})}(z,[n])$, describe the transition
$g\rightarrow cc\bar c\bar c$ in a given color-spin channel $[n]$,
while the LDMEs,
$\langle\mathcal{O}^{T_{4c}(J^{PC})}([n])\rangle$, parameterize
the nonperturbative formation of the physical tetraquark. The SDCs
are obtained by decomposing the color-singlet tetraquark state
into the diquark-antidiquark basis, whereas the LDMEs are
estimated from potential-model calculations through the radial
wave functions evaluated at the origin.

 The
color quantum number $[n]$ specifies the four allowed diquark-antidiquark
configurations, $[3, 3],
[6, 6], [3, 6]$ and $[6, 3]$. A color-singlet tetraquark is constructed in the diquark-antidiquark basis through either the
 $\overline{3}{\otimes}3$ or a
$\overline{6}{\otimes}6$ representation. Assuming the $S$-wave configuration for the
diquark,  antidiquark, and the tetraquark system, the Pauli principle restricts the possible spin assignments.
The $\overline{3}{\otimes}3$ channel contributes to
$J=0, 1$ and 2 states, whereas the $\overline{6}{\otimes}6$ channel is allowed only for $J=0$.
In addition,
$\mathcal{D}_g^{(J^{PC})}(z,[3,6])=\mathcal{D}_g^{(J^{PC})}(z,[6,3])$
with the corresponding LDMEs satisfying
$\left< \mathcal{O}^{T_{4c}(J^{PC})}([3,6])
\right>{\equiv}\left< \mathcal{O}^{T_{4c}(J^{PC})}([6,3])
\right>^{*}$.

The SDCs entering Eq. (\ref{SDC_eq}) are determined through the
standard  QCD - NRQCD matching procedure. The perturbative QCD amplitudes are projected onto NRQCD matrix
elements evaluated for free four-quark states possessing the same
spin and color quantum numbers as the physical tetraquark.
Because the SDCs are insensitive to nonperturbative
hadronization, the bound state $T_{4Q}$ is replaced by the
partonic configuration
$|[Q\,Q][\bar Q\,\bar Q]\rangle$.
The matching is performed at leading order in both
$\alpha_s$ and the heavy-quark velocity $v_Q$, retaining only
the lowest-dimensional NRQCD operators and neglecting derivative
corrections.
Definitions of the relevant LDME operators are given in
Refs.~\cite{R21,R22,R23,R24,R25,R26}, while the explicit SDCs and
the numerical LDME inputs used in this work are collected in
Appendix~A.

The same framework applies to fully bottom tetraquarks produced
in proton collisions~\cite{R23}. For the process
$g\rightarrow T_{4b}$, the fragmentation function at the initial
scale $\mu_0=4m_b$
($m_b=4.9~\mathrm{GeV}$)
has the same analytical structure as that for
$g\rightarrow T_{4c}$ (see Appendix~A). Within the Coulomb
diquark potential model, the corresponding LDMEs satisfy
the scaling relation~\cite{Feng}
\begin{eqnarray}
\frac{\left< \mathcal{O}^{T_{4b}(J^{PC})}([n]) \right>}{\left<
\mathcal{O}^{T_{4c}(J^{PC})}([n]) \right>}=\frac{\left<
\mathcal{O}^{T_{4b}}[C] \right>}{\left< \mathcal{O}^{T_{4c}}[C]
\right>}{\simeq}\left(\frac{m_{b}\alpha_{s}^{[b]}}{m_{c}\alpha_{s}^{[c]}}
\right)^{9}{\simeq}400 ,
\end{eqnarray}
Here $\alpha_s^{[Q]}$ is evaluated at the characteristic scale
$m_Qv_Q$, and $[C]$ denotes Coulomb-dominated dynamics.
The above relation follows from
$|{R}(0)|^2\propto(\alpha_sm_Q)^3$
for each diquark pair, resulting in the ninth-power dependence
that is consistent with the corresponding heavy-quarkonium
scaling behavior~\cite{VSA1,VSA3}.

\subsection{3. Formalism}

In the following,  we use the method developed in detail in
\cite{Block1, Block2, Block3, Block4, BH1, BR1, BR2, BHLK} to
obtain the LFF from the GFF using a Laplace-transform method.
Note that  Eq.~(\ref{LFFx_eq}) can be rewritten as
\begin{eqnarray}\label{LFFx_eq1}
F_{LG}(x,Q^2)=\int_{x}^{1}\frac{dz}{z}\frac{x}{z}C_{L,g}\bigg(\frac{x}{z},Q^2/\mu^2 \bigg) D_{G}(z,Q^2),
\end{eqnarray}
where $F_{LG}(x,Q^2)=xF_{Lg}(x,Q^2)$ and $D_G(z,Q^2)=zD_g(z,Q^2)$.
Changing the variables $x=e^{-\upsilon}$, $z=e^{-w}$,
and introducing the notation $\widehat{f}(\upsilon,Q^2)\equiv f(e^{-\upsilon},Q^2)$,  Eq.~(\ref{LFFx_eq1}) takes the form
\begin{eqnarray}\label{LFFv_eq}
\widehat{F}_{LG}(\upsilon,Q^2)=\int_{0}^{\upsilon}{dw}\widehat{C}_{L,G}\bigg(\upsilon-w,Q^2/\mu^2
 \bigg)\widehat{D}_{G}(w,Q^2),
\end{eqnarray}
where
$\widehat{C}_{L,G}(\upsilon-w){\equiv}e^{-(\upsilon-w)}{C}_{L,g}(e^{-(\upsilon-w}))$.

Taking the Laplace transform of Eq.~(\ref{LFFv_eq}) and noting that
the Laplace transform of the convolution of two functions is given by
\begin{eqnarray} \label{LFFs_eq}
\mathcal{L}\bigg{[}\int_{0}^{\upsilon} dw \hat{C}_{L,G}(\upsilon-w,Q^2/\mu^2
)\widehat{D}_G(w,Q^2); s\bigg{]}&=&\mathcal{L}[\hat{C}_{L,G}(\upsilon,Q^2/\mu^2);s]{\times} \mathcal{L}[\hat{D}_{G}(\upsilon,Q^2);
s] \nonumber \\
&=& \Phi_{L,G}(s, Q^2/\mu^2){\times}\mathcal{D}_{G}(s,Q^2),
\end{eqnarray}
we find the LFF in $s$-space
\begin{eqnarray} \label{LFFs1_eq}
{F}_{LG}(s,Q^2)=\Phi_{L,G}(s, Q^2/\mu^2)\mathcal{D}_{G}(s,Q^2),
\end{eqnarray}
where  ${F}_{LG}(s,Q^2)=\mathcal{L}[\widehat{F}_{LG}(\upsilon,Q^2);s]$, $\Phi_{L,G}(s, Q^2/\mu^2)=\mathcal{L}[\hat{C}_{L,G}(\upsilon,Q^2/\mu^2);s]$, and $\mathcal{D}_{G}(s,Q^2)=\mathcal{L}[\hat{D}_{G}(\upsilon,Q^2);s)]$, respectively.

At this step, we need to introduce the QCD expansions of the coefficient functions. In $s$-space, we have
\begin{eqnarray}
\Phi_{L,G}(s, Q^2)=\sum_{n=1}\Phi_{L,g}^{(n)}(s, Q^2)=\sum_{n=1}\Phi_{L,g}^{(n)}(s)a_{s}^{n}(Q^{2}) ,
\end{eqnarray}
and in $\upsilon$-space, we have
\begin{eqnarray}
\hat{C}_{L,G}(\upsilon,Q^2)=\sum_{n=1}\hat{C}_{L,G}^{(n)}(\upsilon,Q^2)= \sum_{n=1}\hat{C}_{L,G}^{(n)}(\upsilon)a_{s}^{n}(Q^{2}),
\end{eqnarray}
where $\hat{C}_{L,G}^{(n)}(\upsilon)=e^{-\upsilon}C_{L,g}^{(n)}(e^{-\upsilon})$.
It follows that
\begin{eqnarray}\label{Cs_eq}
\Phi_{L,g}^{(n)}(s){\equiv}\mathcal{L}[{\widehat{C}}_{L,G}^{(n)}(\upsilon);
s]=\int_{0}^{\infty} \hat{C}_{L,G}^{(n)}(\upsilon) e^{-s \upsilon} d\upsilon.
\end{eqnarray}
 By utilizing the property  of the Laplace transform of the
evolution equation\footnote{ The fragmentation functions satisfy
evolution equations by the following form:
$$
\frac{{\partial}\mathcal{D}_{i}(x,Q^2)}{\partial{\ln}Q^2}=\sum_{j}\int_{x}^{1}\frac{dz}{z}P_{ji}(\frac{x}{z},a_{s}(Q^2))\mathcal{D}_{j}(z,Q^2),
$$
where $\mathcal{D}_{j}$ represents the fragmentation of the final
parton and $P_{ji}$ is the splitting function.} of GFF in the
$s$-space \cite{Ellis, BHLK}, we obtain
\begin{eqnarray}\label{Dgs_eq}
\dfrac{{\partial}\mathcal{D}_{G}^{T_{nQ}}(s,Q^2)}{{\partial}\ln(Q^2)}=\sum_{n=1}\Phi_{gg}^{(n)}(s,a_{s}(Q^2))
 \mathcal{D}_{G}^{T_{nQ}}(s,Q^2),
\end{eqnarray}
where $\Phi_{gg}^{(n)}(s, a_{s}(Q^2))=\Phi_{gg}^{(n)}(s) a_{s}^n$ and
\begin{eqnarray}\label{Ps_eq}
\Phi_{gg}^{(n)}(s){\equiv}\mathcal{L}[{\widehat{P}}_{gg}^{(n)}(\upsilon);
s]=\int_{0}^{\infty}{\widehat{P}}_{gg}^{(n)}(\upsilon)e^{-s\upsilon}d\upsilon.
\end{eqnarray}
Note that here ${\widehat{P}}_{gg}^{(n)}(\upsilon)=e^{-v}P_{gg}(e^{-v})$.

Using Eqs.~(\ref{LFFs1_eq}) and ~(\ref{Dgs_eq}) we
obtain the LFF in terms of the initial GFF at the scale $Q_0^2$ in $s$-space as
\begin{eqnarray} \label{Laplace2_eq}
{F}_{LG}^{T_{nQ}}(s, Q^{2}) &=&\left[\sum_{n=1}\Phi_{L,g}^{(n)}(s)a_{s}^{n}(Q^{2})\right]\,\mathcal{D}_{G}^{T_{nQ}}(s,
Q_{0}^{2}) \exp
\left[{ \, \, \, \int\limits_{t_{0}}^t}
\sum_{n=1}\Phi_{gg}^{(n)}\left(s,a_{s}\left(t^\prime\right)\right)d{t^\prime}\right] \nonumber\\
&=&
\mathcal{D}_{G}^{T_{nQ}}(s, Q_{0}^{2})\left[\sum_{n=1}\Phi_{L,g}^{(n)}(s)a_{s}^{n}(Q^{2})\right]\, \exp \left[ \, \sum_{n=1}\Phi_{gg}^{(n)}(s){\int\limits_{t_{0}}^{t}}a^{n}_{s}(t^\prime)d {t^\prime}\right]  \nonumber \\
&\simeq&
\mathcal{D}_{G}^{T_{nQ}}(s,Q_{0}^{2})\Biggl[\Phi_{L,g}^{(1)}(s)a_{s}(Q^{2})+\Phi_{L,g}^{(2)}(s)a_{s}^{2}(Q^{2}) \Biggr. +
\Phi_{L,g}^{(1)}(s)\Phi_{gg}^{(1)}(s)a_{s}(Q^{2}){\int\limits_{t_0}^t}a_{s}(t^\prime)dt^\prime\nonumber\\
&&+\Phi_{L,g}^{(3)}(s)a_{s}^{3}(Q^{2})+\Phi_{L,g}^{(1)}(s)\Phi_{gg}^{(2)}(s)a_{s}(Q^{2}){\int\limits_{t_0}^t}a_{s}^{2}(t^\prime)dt^\prime
+\Phi_{L,g}^{(2)}(s)\Phi_{gg}^{(1)}(s)a_{s}^{2}(Q^{2}){\int\limits_{t_0}^t}a_{s}(t^\prime)dt^\prime\nonumber\\
&&+\frac{1}{2}\Phi_{L,g}^{(1)}(s)(\Phi_{gg}^{(1)}(s))^2 a_{s}(Q^{2})({\int\limits_{t_0}^t}a_{s}(t^\prime)dt^\prime)^2
+ \frac{1}{6}\Phi_{L,g}^{(1)}(s)(\Phi_{gg}^{(1)}(s))^3 a_{s}(Q^{2})({\int\limits_{t_0}^t}a_{s}(t^\prime)dt^\prime)^3 \nonumber\\
&&+\Phi_{L,g}^{(1)}(s)\Phi_{gg}^{(1)}(s)\Phi_{gg}^{(2)}(s) a_{s}(Q^{2}){\int\limits_{t_0}^t}a_{s}(t^\prime)dt^\prime {\int\limits_{t_0}^t}a_{s}^{2}(t^\prime)dt^\prime\nonumber\\
&&+\Phi_{L,g}^{(1)}(s)\Phi_{gg}^{(3)}(s)a_{s}(Q^{2}){\int\limits_{t_0}^t}a_{s}^{3}(t^\prime)dt^\prime
+\frac{1}{2}\Phi_{L,g}^{(2)}(s)(\Phi_{gg}^{(1)}(s))^2 a_{s}^{2}(Q^{2})({\int\limits_{t_0}^t}a_{s}(t^\prime)dt^\prime)^2 \nonumber\\
&+& \Biggl. \Phi_{L,g}^{(2)}(s)\Phi_{gg}^{(2)}(s)a_{s}^{2}(Q^{2}){\int\limits_{t_0}^t}a_{s}^{2}(t^\prime)dt^\prime
+ \Phi_{L,g}^{(3)}(s)\Phi_{gg}^{(1)}(s)a_{s}^{3}(Q^{2}){\int\limits_{t_0}^t}a_{s}(t^\prime)dt^\prime
+\Phi_{L,g}^{(4)}a_{s}^{4}(Q^{2})
+ \mathcal{O}(a_{s}^{5}) \Biggr],
    \end{eqnarray}
\noindent
where $\mathcal{D}_{G}^{T{nQ}}(s,Q_0^2)$ denotes the non-perturbative initial gluon
density determined at the starting scale $t_0 \equiv \ln Q_0^2$. It describes
the collinear fragmentation process $g \to T_{nQ}$ for fully charmed and fully bottom tetraquarks
in two quantum configurations: scalar ($J^{PC}=0^{++}$) and tensor ($J^{PC}=2^{++}$).
Here, we ignored $\mathcal{O}(a_{s}^{5})$ terms and higher. The gluon
splitting functions and the longitudinal coefficient functions are
summarized in Appendixes B and C, respectively.\\

 $\mathbf{3.1-}$ Evolution of LFFs up to $\mathcal{O}(a_{s}^{3})$ in the low-$s$ limit\\

 At this order, the LFF is given by
\begin{eqnarray} \label{Laplace3_eq}
{F}_{LG}^{T_{nQ}}(s, Q^{2}) &\simeq&
\mathcal{D}_{G}^{T_{nQ}}(s,Q_{0}^{2})\left[\Phi_{L,g}^{(1)}(s)a_{s}(Q^{2})+\Phi_{L,g}^{(2)}(s)a_{s}^{2}(Q^{2})
+
\Phi_{L,g}^{(1)}(s)\Phi_{gg}^{(1)}(s)a_{s}(Q^{2}){\int\limits_{t_0}^t}a_{s}(t^\prime)dt^\prime \right]. \,
    \end{eqnarray}
\noindent
After applying the inverse Laplace transform from $s$-space to $\upsilon$-space and then transforming back
to $x$-space, the resulting expressions can be obtained analytically in the high-energy limit.
Retaining only the leading terms as $s \to 0$, we find
\begin{eqnarray}\label{LFFlowx_eq}
F_{LG}^{T_{nQ}}(x,Q^2)|_{x{\rightarrow}0}{\simeq}\int_{x}^{1}{\frac{dz}{z}}
\frac{x}{z}C_{L,g}\bigg(\frac{x}{z},Q^2/\mu^2 \bigg) D_{G}^{T_{nQ}}(z,Q_{0}^2)
+32C_{A}C_{F}a_{s}(Q^{2}){\int\limits_{t_0}^t}a_{s}(t^\prime)dt^\prime\int_{x}^{1}{\frac{dz}{z}}{\ln(\frac{z}{x})}D_{G}^{T_{nQ}}(z,Q_{0}^2). \,
\end{eqnarray}

$\mathbf{3.2-}$ Evolution of LFFs up to $\mathcal{O}(a_{s}^{3})$ in general form: \\

Evaluating the inverse Laplace transform of the product $\Phi_{L,g}^{(1)}(s)\Phi_{gg}^{(1)}(s)$, we obtain
\begin{eqnarray}\label{Laplace4_eq}
 {\mathcal{L}^{-1}}\left[
\Phi_{L,g}^{(1)}(s)\Phi_{gg}^{(1)}(s),s;\upsilon\right]&=& \frac{33-2n_{f}}{3} C_F (1-e^{-\upsilon} )  + \\
&& \frac{32}{6} C_A C_F \bigg(-11+6 (1+ e^{- \upsilon}) \upsilon +15   e^{- \upsilon} + 3  e^{- 2\upsilon} -e^{- 3\upsilon} - 6 (1-e^{-\upsilon}) \ln (1 - e^{-\upsilon}) \bigg) .  \nonumber
\end{eqnarray}
The evolution of LFFs up to $\mathcal{O}(a_{s}^{3})$ then follows as
\begin{eqnarray}\label{LFFlowxO3_eq}
F_{LG}^{T_{nQ}}(x,Q^2)= \int_{x}^{1}{\frac{dz}{z}}
\frac{x}{z}C_{L,g}\bigg(\frac{x}{z},Q^2/\mu^2 \bigg) D_{G}^{T_{nQ}}(z,Q_{0}^2)
+a_{s}(Q^{2}){\int\limits_{t_0}^t}a_{s}(t^\prime)dt^\prime\int_{x}^{1}{\frac{dz}{z}} {\widetilde C} \bigg(\frac{x}{z},Q^2/\mu^2 \bigg) D_{G}^{T_{nQ}}(z,Q_{0}^2) ,
\end{eqnarray}
where
\begin{eqnarray}\label{Laplace5_eq}
 {\widetilde C}(x) &=& \frac{33-2n_{f}}{3} C_F (1-x )  + \\
&& \frac{32}{6} C_A C_F \bigg(-11+6 (1+ x) \ln ( \frac{1}{x})+15   x + 3  x^2 - x^3 - 6 (1-x) \ln (1 - x) \bigg) .  \nonumber
\end{eqnarray}

$\mathbf{3.3-}$ Evolution of LFFs up to $\mathcal{O}(a_{s}^{5})$  in the low-$s$ limit \\

The complete LFF in $s$-space at this order is given by Eq. (\ref{Laplace2_eq}).
Neglecting the coefficients $\Phi_{g,g}^{(3)}(s)$, $ \Phi_{L,g}^{(3)}(s)$, $\Phi_{L,g}^{(4)}(s)$, and retaining only
 the leading terms as $s \to 0$,
 Eq. (\ref{Laplace2_eq}) becomes
\begin{eqnarray} \label{Laplace6_eq1}
{F}_{LG}^{T_{nQ}}(s, Q^{2})
&\simeq&
\mathcal{D}_{G}^{T_{nQ}}(s,Q_{0}^{2})\Biggl[\Phi_{L,g}^{(1)}(s)a_{s}(Q^{2})+\Phi_{L,g}^{(2)}(s)a_{s}^{2}(Q^{2}) \Biggr. +
\Phi_{L,g}^{(1)}(s)\Phi_{gg}^{(1)}(s)a_{s}(Q^{2}){\int\limits_{t_0}^t}a_{s}(t^\prime)dt^\prime\nonumber\\
&&+\Phi_{L,g}^{(1)}(s)\Phi_{gg}^{(2)}(s)a_{s}(Q^{2}){\int\limits_{t_0}^t}a_{s}^{2}(t^\prime)dt^\prime
+\Phi_{L,g}^{(2)}(s)\Phi_{gg}^{(1)}(s)a_{s}^{2}(Q^{2}){\int\limits_{t_0}^t}a_{s}(t^\prime)dt^\prime\nonumber\\
&&
+ \Biggl. \Phi_{L,g}^{(2)}(s)\Phi_{gg}^{(2)}(s)a_{s}^{2}(Q^{2}){\int\limits_{t_0}^t}a_{s}^{2}(t^\prime)dt^\prime
+ \mathcal{O}(a_{s}^{5}) \Biggr],
    \end{eqnarray}

Applying the inverse Laplace transform from $s$-space to $\upsilon$-space and then transforming back
to $x$-space, we find
\begin{eqnarray}\label{LFFlowxO5_eq1}
F_{LG}^{T_{nQ}}(x,Q^2)|_{x{\rightarrow}0}&{\simeq}&\int_{x}^{1}{\frac{dz}{z}}
\frac{x}{z}C_{L,g}\bigg(\frac{x}{z},Q^2/\mu^2 \bigg) D_{G}^{T_{nQ}}(z,Q_{0}^2)
+32C_{A}C_{F}a_{s}(Q^{2}){\int\limits_{t_0}^t}a_{s}(t^\prime)dt^\prime\int_{x}^{1}{\frac{dz}{z}}{\ln(\frac{z}{x})}D_{G}^{T_{nQ}}(z,Q_{0}^2)
\nonumber\\
&& - \frac{128}{3}C^2_{A}C_{F}\bigg( a_{s}(Q^{2}){\int\limits_{t_0}^t}a^2_{s}(t^\prime)dt^\prime+
2 a^2_{s}(Q^{2}){\int\limits_{t_0}^t}a_{s}(t^\prime)dt^\prime \bigg) \int_{x}^{1}{\frac{dz}{z}}{\ln^3(\frac{z}{x})}D_{G}^{T_{nQ}}(z,Q_{0}^2)
\nonumber\\
&& - \frac{512}{15}C^3_{A}C_{F} a^2_{s}(Q^{2}){\int\limits_{t_0}^t}a^2_{s}(t^\prime)dt^\prime \int_{x}^{1}{\frac{dz}{z}}{\ln^5(\frac{z}{x})}D_{G}^{T_{nQ}}(z,Q_{0}^2) + \mathcal{O}(a_{s}^{5}) .
\end{eqnarray}

\subsection{4. Results and Conclusion}

The QCD scale parameter $\Lambda$ is determined from the one- and two-loop running coupling $\alpha_s$, normalized at the $Z$-boson mass, with $\alpha_s(M_Z)=0.1185$~\cite{R21,R22,R23,R24,R25,R26}. The charm and bottom quark masses are taken to be $m_{c}=1.5~\mathrm{GeV}$ and $m_{b}=4.9~\mathrm{GeV}$, respectively.

In Figs.~1 and 2, we show the $z$ dependence of the gluon fragmentation functions, $zD_g^{T_{4Q}}$, for fully charmed and fully bottomed tetraquark systems, respectively. The $0^{++}$ and $2^{++}$ channels are shown in the top-left and top-right panels, respectively, at the initial scale $\mu=4m_Q$. The uncertainty bands reflect the uncertainties associated with the color-composite LDMEs, as discussed in Appendix~A. We observe that the initial-scale gluon fragmentation functions for the $g\rightarrow T_{4Q}(0^{++})$ and $g\rightarrow T_{4Q}(2^{++})$ channels are consistent with the results of Refs.~\cite{R22,R23}, including their associated uncertainties. Using the GFFs at the initial scale, we calculate the corresponding LFFs for the $g\rightarrow T_{4Q}(0^{++})$ and $g\rightarrow T_{4Q}(2^{++})$ channels according to Eq.~(\ref{LFF_eq}) at LO accuracy. The resulting LFFs, $F_{Lg}^{T_{4Q}(0^{++})}$ and $F_{Lg}^{T_{4Q}(2^{++})}$, are shown in the bottom-left and bottom-right panels of Figs.~1 and 2, respectively, at the initial scale $\mu=4m_Q$, for fully charmed and fully bottomed tetraquark systems. The corresponding uncertainties are also shown. These results are consistent with the OPAL FFs reported in Ref.~\cite{OPAL}\footnote{The OPAL results in Ref.~\cite{OPAL} are presented with a factor $\frac{\pi}{2\alpha_s C_F}$.}. We observe that the LFFs increase as $x$ decreases for both the $g\rightarrow T_{4Q}(0^{++})$ and $g\rightarrow T_{4Q}(2^{++})$ fragmentation channels in Figs.~1 and 2.\\

Using the LFFs at the initial scale and at LO accuracy, we determine the ratio of the longitudinal to the total cross section arising from the $g\rightarrow T_{4Q}(0^{++})$ and $g\rightarrow T_{4Q}(2^{++})$ channels, as follows:
\begin{eqnarray}\label{VSigmaL_eq}
\frac{\sigma_{Lg}}{\sigma_{\mathrm{tot}}}{\equiv}\frac{1}{2}\int_{0}^{1}{dx}\int_{x}^{1}\frac{dz}{z}\frac{x}{z}C_{L,g}^{(1)}\bigg(\frac{x}{z},\frac{Q^2}{\mu^2}\bigg)
\bigg[zD_{g}^{T_{4Q}(0^{++})}(z,\mu^2)+zD_{g}^{T_{4Q}(2^{++})}(z,\mu^2)\bigg],
\end{eqnarray}
where, at low $x$, the calculated values of the ratio for the $g\rightarrow T_{4c}(0^{++}~\mathrm{and}~2^{++})$ and $g\rightarrow T_{4b}(0^{++}~\mathrm{and}~2^{++})$ channels are given, respectively, by
\begin{eqnarray}\label{RatioVc_eq}
10^{6}{\times}\frac{\sigma_{Lg}^{g\rightarrow
T_{4c}}}{\sigma_{\mathrm{tot}}}{\simeq}(0.036{\pm}0.008)+(0.043{\pm}0.009)=0.079{\pm}0.017.
\end{eqnarray}
and
\begin{eqnarray}\label{RatioVb_eq}
10^{8}{\times}\frac{\sigma_{Lg}^{g\rightarrow
T_{4b}}}{\sigma_{\mathrm{tot}}}{\simeq}(0.010{\pm}0.002)+(0.012{\pm}0.003)=0.022{\pm}0.005.
\end{eqnarray}
Both results include the corresponding uncertainties.\\

\begin{figure}
\includegraphics[width=0.95\textwidth]{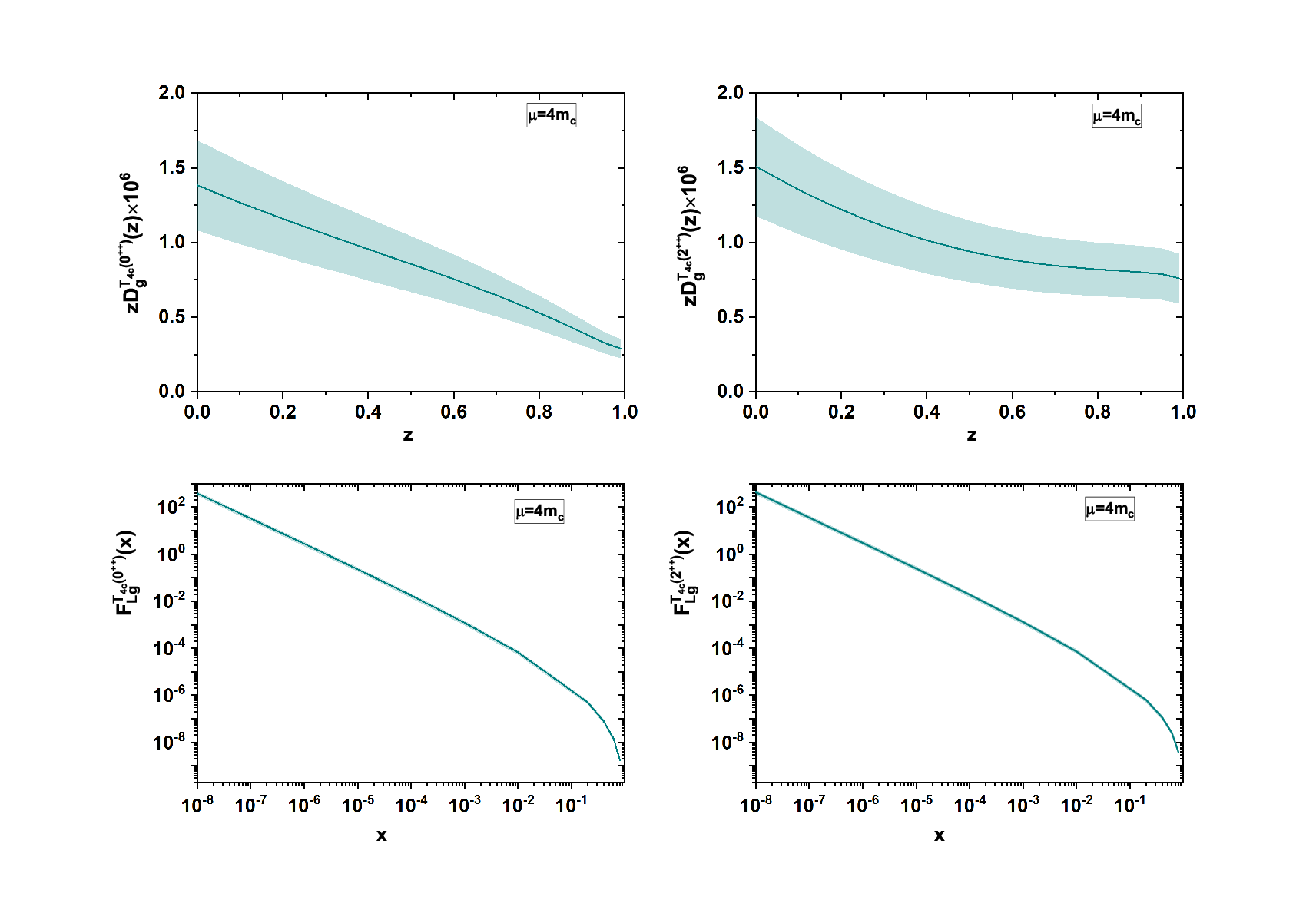}
\caption{The gluon fragmentation functions for the
$T_{4c}(0^{++})$ state (upper left) and the $T_{4c}(2^{++})$
radial excitation (upper right) at the initial scale $\mu=4m_c$,
together with their associated uncertainties. The corresponding
LFFs for the $g\rightarrow T_{4c}(0^{++})$ (lower left) and
$g\rightarrow T_{4c}(2^{++})$ (lower right) fragmentation channels
are also shown, together with their associated uncertainties.
}\label{Fig1}
\end{figure}
\begin{figure}
\includegraphics[width=0.95\textwidth]{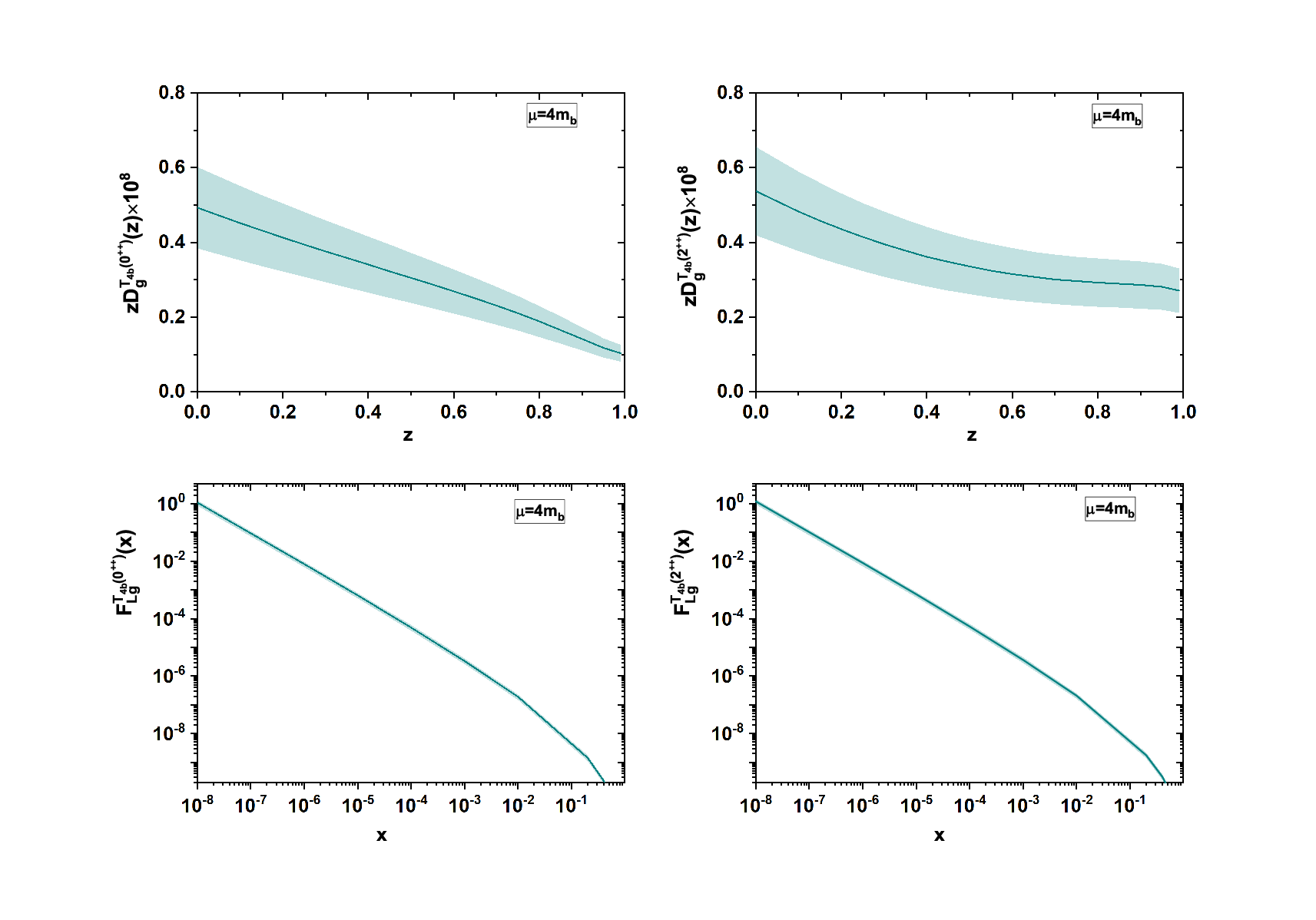}
\caption{Same as Fig.~1, but for fully bottomed tetraquark
systems at the initial scale $\mu=4m_b$.
}\label{Fig2}
\end{figure}

In Fig.~3, we present the evolution of the LFFs\footnote{Here, in Figs.~3 and 4, we plot $F_{LG}=xF_{Lg}$, in contrast to $F_{Lg}$ in Figs.~1 and 2.} at NLO accuracy, including terms up to $\mathcal{O}(a_{s}^{3})$ (i.e., Eqs.~(\ref{LFFlowx_eq}) and (\ref{LFFlowxO3_eq})), for the gluon fragmentation channels into the $T_{4Q}(0^{++})$ and $T_{4Q}(2^{++})$ states. The LFFs are plotted as functions of the variable $x$ at the renormalization scale $\mu^2=\mu_{0}^2+Q^2$, using the GFFs at the initial scale $\mu_{0}=4m_{Q}$. In this figure, we choose $Q=10m_{Q}$ to study the evolution of the LFFs over a wide range of $x$ for fully charmed and fully bottomed tetraquark systems. We observe that the LFFs increase as $x$ decreases. We also find that the LFFs in the $2^{++}$ channel are larger than those in the $0^{++}$ channel for both fully charmed and fully bottomed tetraquark systems. Furthermore, the LFFs for fully charmed tetraquark systems are larger than those for fully bottomed tetraquark systems.\\
\begin{figure}
\includegraphics[width=0.95\textwidth]{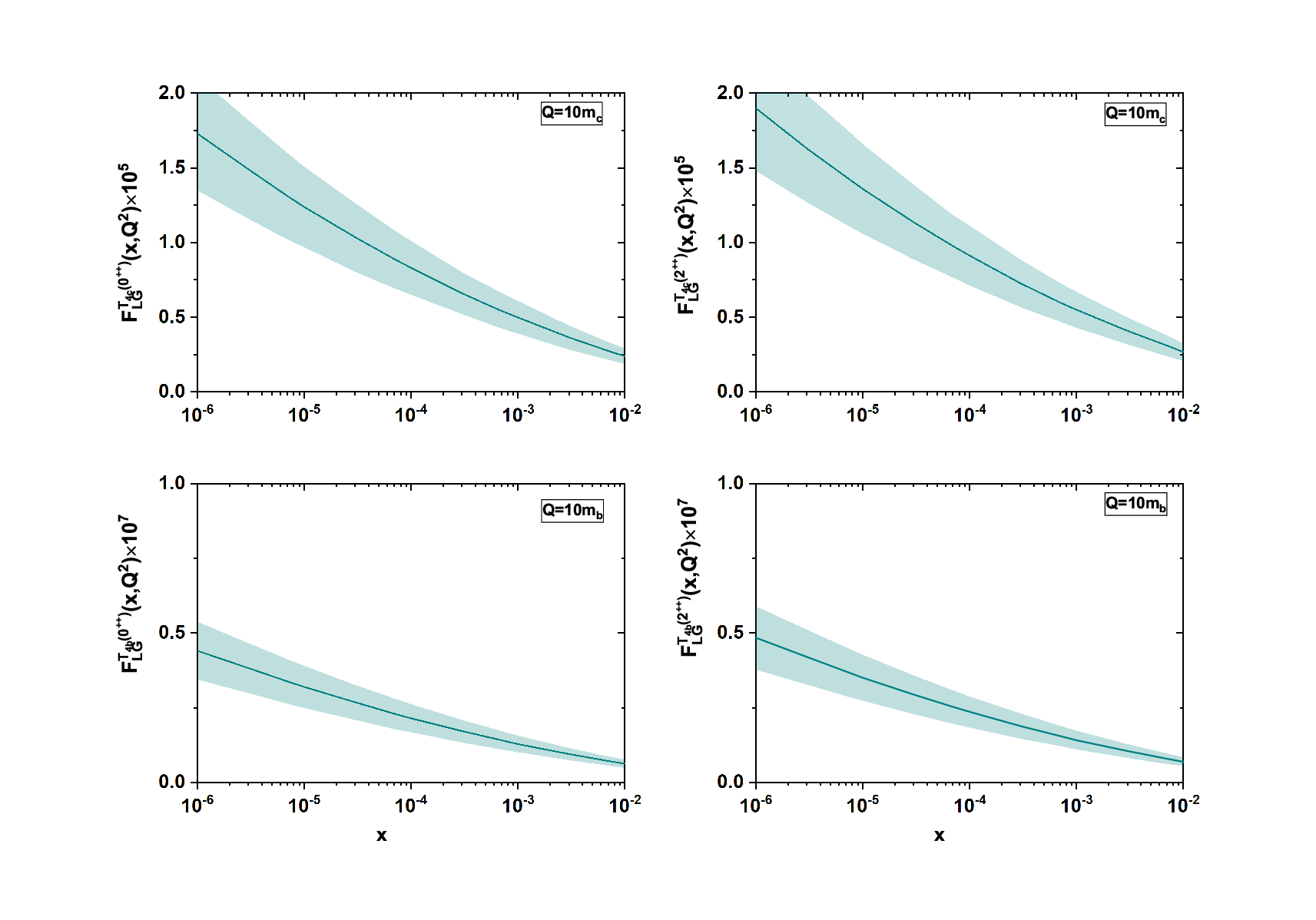}
\caption{The LFFs at $\mathcal{O}(a_{s}^{3})$ at NLO accuracy for the $g\rightarrow T_{4c}(0^{++})$ (upper left), $g\rightarrow T_{4c}(2^{++})$ (upper right), $g\rightarrow T_{4b}(0^{++})$ (lower left), and $g\rightarrow T_{4b}(2^{++})$ (lower right) fragmentation channels, shown as functions of $x$ at the renormalization scale $\mu^2=\mu_{0}^2+Q^2$. The corresponding uncertainty bands are also shown.
}\label{Fig3}
\end{figure}
\begin{figure}
\includegraphics[width=0.95\textwidth]{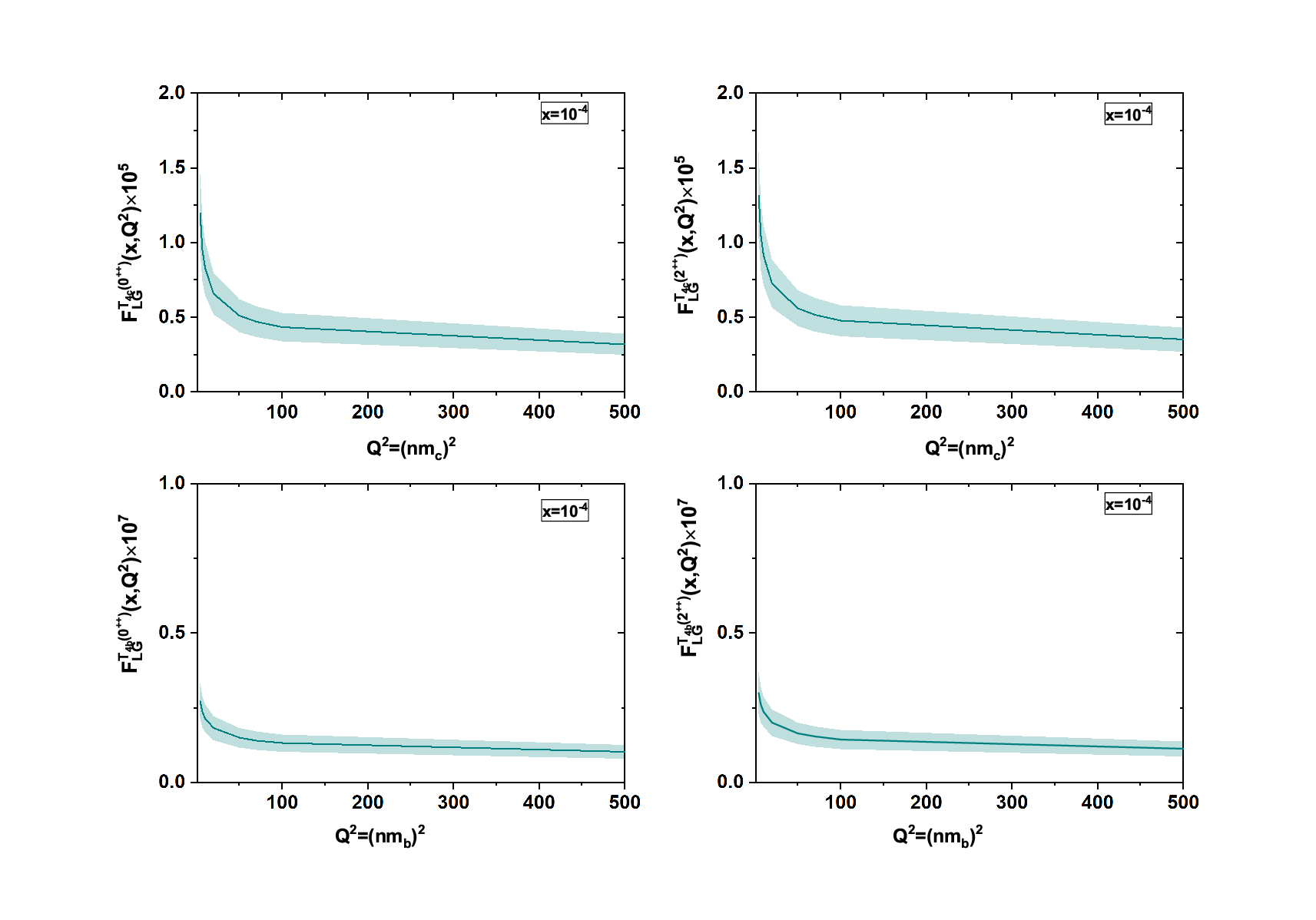}
\caption{The LFFs at NLO accuracy, including terms up to $\mathcal{O}(a_s^3)$, as functions of the evolution scale $Q^2=(nm_Q)^2$ (with $n{\geqslant}4$) for the $g\rightarrow T_{4c}(0^{++})$ (upper left), $g\rightarrow T_{4c}(2^{++})$ (upper right), $g\rightarrow T_{4b}(0^{++})$ (lower left), and $g\rightarrow T_{4b}(2^{++})$ (lower right) fragmentation channels at $x=10^{-4}$. The corresponding uncertainty bands are also shown. The renormalization scale is set to $\mu^2=\mu_0^2+Q^2$, with $\mu_0=4m_Q$.
}\label{Fig4}
\end{figure}

In Fig.~4, we investigate the scale dependence of the LFFs for the gluon fragmentation channels $g\rightarrow T_{4Q}(0^{++})$ and $g\rightarrow T_{4Q}(2^{++})$ at fixed $x=10^{-4}$. The results are obtained at NLO accuracy, including terms up to $\mathcal{O}(a_s^3)$, with the evolution scale chosen as $\mu^2=\mu_0^2+Q^2$, where $Q=nm_Q$ (with $n{\geqslant}4$) and $\mu_0=4m_Q$. The upper and lower panels show the results for fully charmed and fully bottomed tetraquark systems, respectively, while the left and right panels correspond to the scalar and tensor channels.

As can be seen, the LFFs decrease with increasing evolution scale $Q$ in all four fragmentation channels. This decrease is relatively pronounced at lower values of $Q$, whereas the variation becomes considerably milder as $Q$ increases. At larger evolution scales, the LFFs exhibit a much weaker dependence on $Q$ and tend towards an approximately flat behavior over the range considered. This trend is observed for both charmed and bottomed tetraquark systems, and the corresponding LDME uncertainty bands are also shown. Furthermore, the LFFs in the tensor channel remain larger than those in the scalar channel for both heavy-quark systems. Similarly, the LFFs for fully charmed tetraquarks are larger than those for fully bottomed tetraquarks. These results illustrate the dependence of the longitudinal fragmentation functions on the evolution scale while preserving the relative hierarchy among the different tetraquark channels.

In Fig.~5, we present our theoretical predictions, together with the associated uncertainties, for the LFFs in the production of scalar $(0^{++})$ and tensor $(2^{++})$ tetraquarks containing charm (upper panels) and bottom (lower panels), over a wide range of center-of-mass energies corresponding to the HL-LHC ($\sqrt{s}=14~\mathrm{TeV}$) and the FCC ($\sqrt{s}=100~\mathrm{TeV}$), at $Q=100m_{Q}$, where $x=Q^2/s$. We observe that the LFFs increase with increasing $\sqrt{s}$. The increase in the LFFs for the $g\rightarrow T_{4b}$ fragmentation channels is smaller than that for the $g\rightarrow T_{4c}$ channels. Moreover, the increase for the $2^{++}$ states is larger than that for the $0^{++}$ states.\\
\begin{figure}
\includegraphics[width=0.95\textwidth]{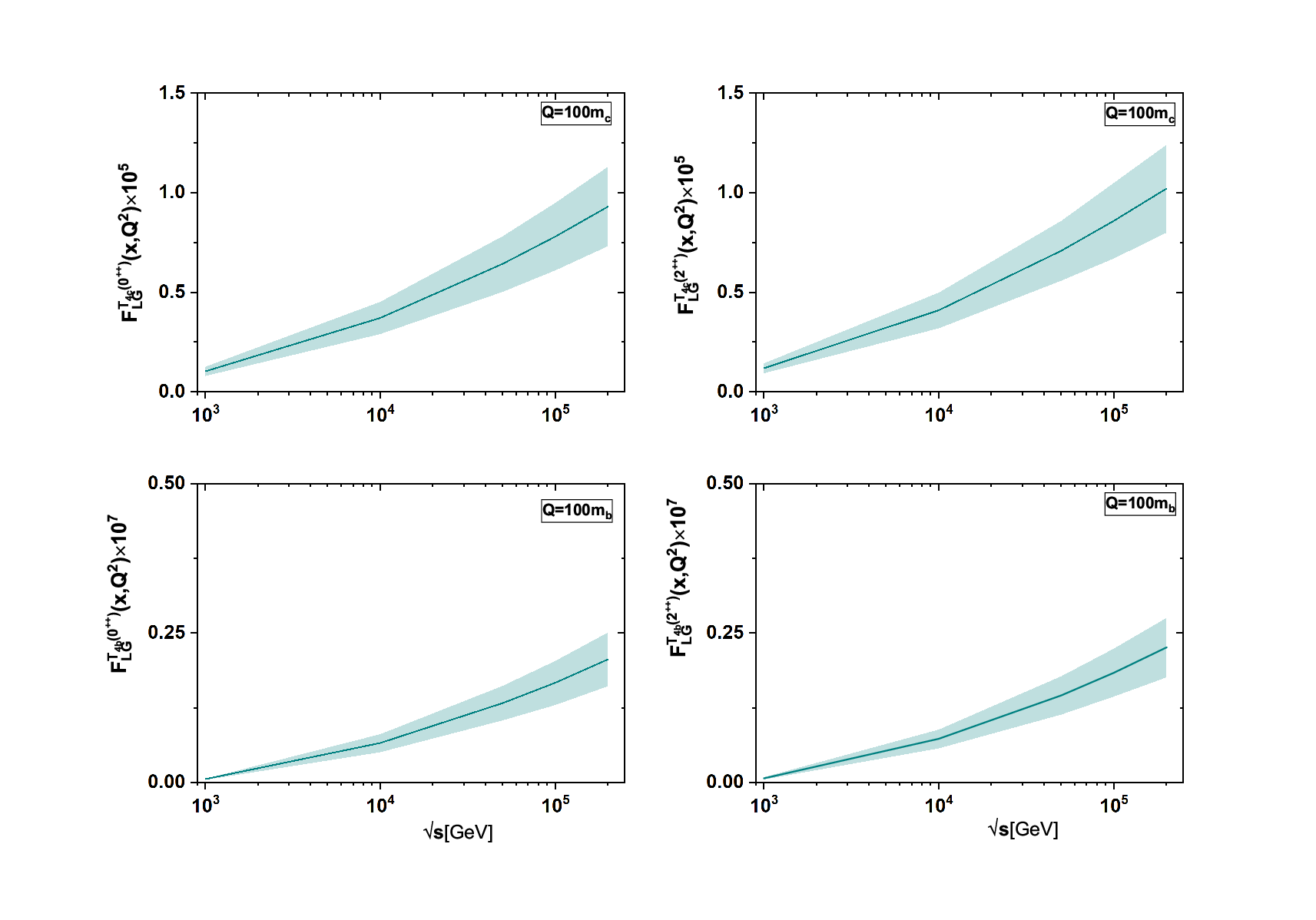}
\caption{The LFFs at $\mathcal{O}(a_{s}^{3})$ at NLO accuracy for the $g\rightarrow T_{4c}(0^{++})$ (upper left), $g\rightarrow T_{4c}(2^{++})$ (upper right), $g\rightarrow T_{4b}(0^{++})$ (lower left), and $g\rightarrow T_{4b}(2^{++})$ (lower right) fragmentation channels, shown as functions of $\sqrt{s}$ at $Q=100m_{Q}$ and at the renormalization scale $\mu^2=\mu_{0}^2+Q^2$, where $x=Q^2/s$. The corresponding uncertainty bands are also shown.
}\label{Fig5}
\end{figure}

In conclusion, we have investigated the longitudinal fragmentation functions (LFFs) associated with gluon fragmentation into fully charmed and fully bottomed tetraquark states in the scalar ($0^{++}$) and tensor ($2^{++}$) channels. Using the initial-scale gluon fragmentation functions within the TQ4Q1.0 and TQ4Q2.0 frameworks, we have derived analytical expressions for the LFFs by solving the DGLAP evolution equations with the Laplace-transform technique at LO and NLO accuracy.

Our numerical results show that the initial-scale gluon fragmentation functions and the corresponding longitudinal fragmentation functions are consistent with previous theoretical calculations within their uncertainties. The LFFs increase as the momentum fraction $x$ decreases for both scalar and tensor channels. We also find that the tensor-channel contributions are larger than those of the scalar channel, while fully charmed tetraquark systems exhibit larger LFFs than fully bottomed systems over a broad range of $x$. These differences reflect the dependence of gluon fragmentation on the spin configuration and heavy-quark mass of the tetraquark states.

Furthermore, the NLO evolution results indicate that the LFFs increase towards smaller values of $x$, whereas their magnitudes decrease with increasing evolution scale for $Q>4m_Q$. The theoretical uncertainties associated with the long-distance matrix elements (LDMEs) have also been incorporated into our numerical predictions, providing an estimate of the uncertainties in the calculated fragmentation functions.

Finally, we have presented predictions for the LFFs of fully heavy tetraquark states at high-energy colliders, considering center-of-mass energies of $\sqrt{s}=14$ TeV for the LHC and $\sqrt{s}=100$ TeV for the FCC. These predictions, obtained at $Q=100m_Q$, provide a theoretical reference for studying the longitudinal component of gluon fragmentation into exotic fully heavy tetraquarks at present and future high-energy facilities.\\

\subsection{Appendix A}

The gluon fragmentation functions~\cite{R22} into the fully charmed
tetraquark states $T_{4c}(0^{++})$ and $T_{4c}(2^{++})$ are
evaluated at the initial factorization scale $\mu_{0}=4m_{c}$.
They are expressed as linear combinations of the short-distance
coefficients associated with the color configurations
$[3,3]$, $[6,6]$, $[3,6]$, and $[6,3]$,
\begin{eqnarray}\label{CoefA1_eq}
D_{g}^{T_{4c}(0^{++})}(z,4m_{c})&=&\frac{\mathrm{GeV}^{9}}{m_{c}^{9}}\bigg{[}(0.0347{\pm}0.0076)\mathcal{D}_{g}^{(0^{++})}
(z,[3,3])+(0.0128{\pm}0.0028)\mathcal{D}_g^{(0^{++})}
(z,[6,6])\nonumber\\
&&+ (0.0422{\pm}0.0092)\mathcal{D}_{g}^{(0^{++})} (z,[3,6])
\bigg{]},
\end{eqnarray}
and
\begin{eqnarray}\label{CoefA2_eq}
D_{g}^{T_{4c}(2^{++})}(z,4m_{c})&=&\frac{\mathrm{GeV}^{9}}{m_{c}^{9}}\bigg{[}(0.072{\pm}0.0158)\mathcal{D}_{g}^{(2^{++})}
(z,[3,3]) \bigg{]},
\end{eqnarray}
where $m_{c}=1.5~\mathrm{GeV}$ denotes the charm-quark mass.  The
color-composite LDMEs, $\mathcal{O}^{T_{4c}(J^{PC})}([n])$ and
$\mathcal{O}^{T_{4b}(J^{PC})}([n])$, are defined in a
color-composite basis consistent with the diquark-antidiquark
clustering and are extracted from potential NRQCD calculations for
the scalar and tensor channels. The authors of
Refs.~\cite{R21,R22,R23,R24,R25,R26} systematically propagated the
associated LDME uncertainties to the FFs, thereby accounting for
the theoretical uncertainties in the nonperturbative hadronization
of the tetraquark states. The resulting uncertainty bands allow
TQ4Q1.1 to be used not only for high-energy phenomenological
predictions but also to assess the model dependence of
exotic-hadron formation. The corresponding short-distance
coefficients are given by
\begin{eqnarray}\label{CoefA3_eq}
D_{g}^{(0^{++})}(z,[3,3])&=&\frac{\pi^2\alpha_{s}^{4}(4m_{c})}{497664z(2-z)^{2}(3-z)}
[186624-430272z+511072z^2-425814z^3+217337z^4-61915z^5+7466z^6\nonumber\\
&&+42(1-z)(2-z)(3-z)(-144+634z-358z^2+70z^3)\ln(1-z)
+36(2-z)(3-z)(144-634z\nonumber\\
&&+749z^2-364z^3+74z^4)\ln(1-\frac{z}{2})+12(2-z)(3-z)(72-362z+361z^2-136z^3+23z^4)\ln(1-\frac{z}{3})],\nonumber\\
\end{eqnarray}

\begin{eqnarray}\label{CoefA4_eq}
D_{g}^{(0^{++})}(z,[6,6])&=&\frac{\pi^2\alpha_{s}^{4}(4m_{c})}{331776z(2-z)^{2}(3-z)}[186624-430272z
+617824z^2-634902z^3\nonumber\\
&&+374489z^4-115387z^5+14387z^6-6(1-z)(2-z)(3-z)(-144-2166z+1015z^2+70z^3)\ln(1-z)\nonumber\\
&&-156(2-z)(3-z)(144-1242z+1693z^2-876z^3+170z^4)\ln(1-\frac{z}{2})+300(2-z)(3-z)(72\nonumber\\
&&-714z+953z^2-472z^3+87z^4)\ln(1-\frac{z}{3})],
\end{eqnarray}

\begin{eqnarray}\label{CoefA5_eq}
D_{g}^{(0^{++})}(z,[3,6])&=&\frac{\pi^2\alpha_{s}^{4}(4m_{c})}{165888z(2-z)^{2}(3-z)}[186624-430272z
+490720z^2-394422z^3+199529z^4-57547z^5+7082z^6\nonumber\\
&&+6(1-z)(2-z)(3-z)(-432+3302z-1855z^2+210z^3)\ln(1-z)-12(2-z)(3-z)(720\nonumber\\
&&-2258z+2329z^2-1052z^3+226z^4)\ln(1-\frac{z}{2})+12(2-z)(3-z)(936-4882z\nonumber\\
&&+4989z^2-1936z^3+331z^4)\ln(1-\frac{z}{3})],
\end{eqnarray}

\begin{eqnarray}\label{CoefA6_eq}
D_{g}^{(2^{++})}(z,[3,3])&=&\frac{\pi^2\alpha_{s}^{4}(4m_{c})}{622080z^2(2-z)^{2}(3-z)}[(46656
-490536z+1162552z^2-1156308z^3+595421z^4-170578z^5\nonumber\\
&&+21212z^6)2z+3(1-z)(2-z)(3-z)(-20304-31788z+73036z^2-36574z^3\nonumber\\
&&+7975z^4)\ln(1-z)+33(2-z)(3-z)(1296+1044z-9224z^2+9598z^3
-3943z^4+725z^5)\ln(1-\frac{z}{3})],\nonumber\\
\end{eqnarray}

\begin{eqnarray}\label{CoefA7_eq}
D_{g}^{(2^{++})}(z,[6,6])=0,
\end{eqnarray}

 \begin{eqnarray}\label{CoefA8_eq}
D_{g}^{(2^{++})}(z,[3,6])=0.
\end{eqnarray}

The corresponding expressions for the fully bottom tetraquark
states are obtained at the initial scale
$\mu_{0}=4m_{b}$ and have the same analytical structure as those
for the charmed system, with the appropriate mass and LDME
normalization~\cite{R22},
\begin{eqnarray}\label{CoefA9_eq}
D_{g}^{T_{4b}(0^{++})}(z,4m_{b})&=&\frac{\mathrm{GeV}^{9}}{m_{b}^{9}}\bigg{[}(13.88{\pm}3.05)\mathcal{D}_{g}^{(0^{++})}
(z,[3,3])+(5.12{\pm}1.13)\mathcal{D}g^{(0^{++})}
(z,[6,6])\nonumber\\
&&+ (16.88{\pm}3.72)\mathcal{D}_{g}^{(0^{++})} (z,[3,6]) \bigg{]},
\end{eqnarray}
and
\begin{eqnarray}\label{CoefA10_eq}
D_{g}^{T_{4b}(2^{++})}(z,4m_{b})&=&\frac{\mathrm{GeV}^{9}}{m_{b}^{9}}\bigg{[}(28.8{\pm}6.34)\mathcal{D}_{g}^{(2^{++})}
(z,[3,3]) \bigg{]},
\end{eqnarray}
where $m_{b}=4.9~\mathrm{GeV}$ is the bottom-quark mass.\\

\subsection{Appendix B}

The splitting functions for fragmentation are the same as those
for deep inelastic scattering (DIS) at leading order, but they
differ at higher orders. For completeness, we list the LO and NLO
gluon splitting kernels used in the DGLAP evolution of the gluon
fragmentation function. At leading order,
\begin{equation}\label{CoefB1 eq}
P_{gg}^{(0)}(z)=12[\frac{z}{(1-z)}_{+}+\frac{1-z}{z}+z(1-z)]+\frac{33-2n_{f}}{3}\delta(1-z)
\end{equation}
 where the plus distribution is defined by
\begin{equation}\label{CoefB2_eq}
\int_{x}^{1}\frac{f(z)}{(1-z)}_{+}dz=\int_{x}^{1}\frac{f(z)-f(1)}{1-z}dz+f(1)\ln(1-x),
\end{equation}
and the leading-order (LO) coefficient
$\Phi^{(1)}_{gg}(s)$ in $s$-space is given by
 \ba \label{CoefB3_eq}
\Phi^{(1)}_{gg}(s) = \frac{33-2n_{f}}{3}+ 4C_A\left[\frac{1}{s}-\frac{2}{s+1} + \frac{1}{s+2}-\frac{1}{s+3}-\psi(s+1)-\gamma_{E} \right],
 \ea \noindent
 where $\psi(s)$ is the digamma function and $\gamma_{E}
\simeq 0.5772156$ is Euler's constant.\\
The small-$x$ limit of the gluon splitting function of $P_{gg}$ is given by
\cite{Ellis} is
 \ba \label{CoefPgg_eq}
P_{gg}{\rightarrow}
\frac{4C_{A}}{x}-a_{s}\frac{16C_{A}^2}{x}\ln^{2}x. \ea \noindent
The evaluation of the next-to-leading-order (NLO) coefficients is
straightforward but too lengthy to be included here.
Keeping only the leading terms in the limit $s \to 0$, we obtain
 \ba \label{CoefB4_eq}
\left. \Phi^{(2)}_{gg}(s)\right\vert_{s \to 0} \simeq
-{32C_{A}^2  \over s^3}  \ea \noindent
where  $C_{A}=N_{c}$. Therefore, in the small-$s$ limit,  the
splitting functions are given by
 \ba \label{CoefB5_eq}
\left.
\Phi^{(1)}_{gg}(s,a_{s})+\Phi^{(2)}_{gg}(s,a_{s})\right\vert_{s
\to 0} \simeq a_{s}\frac{4C_{A}}{s} - a_{s}^2{32C_{A}^2\over
s^3} . \ea \noindent

\subsection{Appendix C}

The longitudinal coefficient functions in the
$\overline{\mathrm{MS}}$-scheme for gluon fragmentation at
LO and NLO, respectively,  are given by \cite{Ellis,Rijken}
 \ba \label{CoefC1_eq}
C^{(1)}_{L,g}(z)=8C_{F}\left(\frac{1}{z}-1\right) \ea \noindent
and
 \ba \label{CoefCNLO_eq}
C^{(2)}_{L,g}(z)&=&C_{F}^{2}\bigg\{[16\ln(z)-8+16z^{-1}-8z]\ln(\frac{Q^2}{\mu^2})
+\left(-\frac{32}{3}+\frac{64}{5}z^{-2}+\frac{32}{15}z^3\right)(\mathrm{Li}_{2}(-z)+\ln(z)\ln(1+z))\nonumber\\
&&+16\mathrm{Li}_{2}(1-z)+16\ln(z)\ln(1-z)+\frac{32}{15}\zeta(2)z^3+\left(24-\frac{16}{15}z^3
\right)\ln^{2}z+(-24+32z^{-1}-8z)\ln(1-z)\nonumber\\
&&+\left(-\frac{8}{5}+\frac{96}{5}z^{-1}-\frac{224}{15}z-\frac{32}{15}z^2\right)\ln(z)+\frac{24}{5}-
\frac{96}{5}z^{-1}+\frac{248}{15}z-\frac{32}{15}z^2
\bigg\}+C_{A}C_{F}\bigg\{\bigg[(-32+32z^{-1})\ln(1-z)\nonumber\\
&&-(32+32z^{-1})\ln(z)+80-\frac{272}{3}z^{-1}+16z-
\frac{16}{3}z^2\bigg]\ln(\frac{Q^2}{\mu^2})+(32+32z^{-1})(\mathrm{Li}_{2}(-z)+\ln(z)\ln(1+z))\nonumber\\
&&-\frac{64}{z}\mathrm{Li}_{2}(1-z)-64\ln(z)\ln(1-z)+\zeta(2)(-64+96z^{-1})+(-16+16z^{-1})\ln^{2}(1-z)
-(48+64z^{-1})\ln^{2}(z)\nonumber\\
&&+\left(144-\frac{464}{3}z^{-1}+16z-\frac{16}{3}z^2
\right)\ln(1-z)+\left(112-\frac{352}{3}z^{-1}+32z-\frac{16}{3}z^2\right)\ln(z)\nonumber\\
&&-\frac{320}{3}+\frac{448}{3}z^{-1}-\frac{160}{3}z+\frac{32}{3}z^2\bigg\},
\ea \noindent
where $\mathrm{Li}_{2}$ denotes the dilogarithm function,
 \ba \label{Coefdlog_eq}
\mathrm{Li}_{2}(z)&=&-\int_{0}^{z}dy\frac{\ln(1-y)}{y}=\frac{z}{1^2}+\frac{z^2}{2^2}+\frac{z^3}{3^2}+...~
\mathrm{for}~|z|{\leq}1.
 \ea \noindent
The mass factorization scale $\mu$ is set equal to the
renormalization scale, with $\mu^2=(4m_{Q})^2+Q^2$ or
$\mu^2=(4m_{Q})^2$.\\
The longitudinal coefficient function $\Phi^{(1)}_{L,g}$ in
$s$-space is given by
 \ba \label{CoefC2_eq}
\Phi^{(1)}_{L,g}(s)=8C_{F}\left(\frac{1}{s}-\frac{1}{s+1}\right).
\ea \noindent
 Keeping only the leading terms in the limit $s \to 0$, the NLO
longitudinal coefficient function in the
$\overline{\mathrm{MS}}$-scheme for gluon fragmentation is given by
 \ba \label{CoefB4_eq}
\left. \Phi^{(2)}_{L,g}(s)\right\vert_{s \to 0} \simeq
-{128C_{A}C_{F}\over s^3} \ea \noindent
where $C_{F}= (N_{c}^2-1)/2N_{c}$. Therefore, in the small-$s$ limit,
 the longitudinal coefficient functions are given by
 \ba \label{CoefB5_eq}
\left.
\Phi^{(1)}_{L,g}(s,a_{s})+\Phi^{(2)}_{L,g}(s,a_{s})\right\vert_{s
\to 0} \simeq a_{s}\frac{8C_{F}}{s} -
a_{s}^2{128C_{A}C_{F}\over s^3}. \ea \noindent

\subsection{ACKNOWLEDGMENTS}

This work is based upon
research funded by Iran National Science Foundation
(INSF) under project NO.40504271.



\newpage
\begin{thebibliography}{99}

\bibitem{Ellis} R.K.Ellis, W.J.Stirling and B.R.Webber, "\textit{QCD and Collider Physics}" Cambridge Univeristy press
(1996).
\bibitem{SP} W.Furmanski and R.Petronzio, Phys.Lett.B {\bf97}, 437
(1980).
\bibitem{NW} P. Nason and B.R. Webber, Nucl. Phys. B {\bf421}, 473 (1994).
\bibitem{AMN} G. Altarelli, Phys. Rep. {\bf81}, 1 (1982);\\
 B. Mele and P. Nason, Nucl.Phys. B {\bf361}, 626 (1991).
\bibitem{Rijken} P.J.Rijken and W.L. van Neerven,  Phys. Lett.B {\bf386},
422 (1996); arXiv[hep-ph]:9604436.
\bibitem{ALEPH}
D. Buskulic et al. [ALEPH collaboration], Phys. Lett.B {\bf357},
487 (1995).
\bibitem{OPAL} R. Akers et al. [OPAL collaboration], Z. Phys. C
{\bf68},203 (1995).
\bibitem{R11} X. Gao, Y. Jia, L. Li and X. Xiong, Chinese Phys. C {\bf41} 023103 (2017).
\bibitem{R1} E.Braaten and T.Chiang Yuan, Phys. Rev. Lett. {\bf71}, 1673 (1993).
\bibitem{R21} F. G. Celiberto, Eur. Phys. J. C {\bf84}, 384
(2024); Symmetry {\bf16}, 550 (2024); arXiv[hep-ph]:2412.05661;
Eur. Phys. J. C {\bf85}, 1395 (2025); Hong-Hao Ma, Zheng-Kui Tao and Juan-Juan
Niu, arXiv[hep-ph]:2502.20891.
\bibitem{R22} F. G. Celiberto, G. Gatto and A. papa, Eur. Phys. J. C {\bf84}, 1071
(2024).
\bibitem{R23} F. G. Celiberto and G. Gatto, Phys. Rev. D {\bf111}, 034037
(2025).
\bibitem{R24} F. G. Celiberto, Phys.Rev.D {\bf113}, 114037 (2026).
\bibitem{R25} F. G. Celiberto, Phys. Rev. D {\bf112}, 074023 (2025).
\bibitem{Belle} S. K. Choi et al. [Belle], Phys. Rev. Lett. {\bf91}, 262001
(2003).
\bibitem{LHCb} R. Aaij et al. [LHCb], Sci. Bull. {\bf65}, 1983 (2020).
\bibitem{Feng} F. Feng, Y. Huang, Y. Jia, W.-L. Sang, X. Xiong, and J.-Y. Zhang,
Phys. Rev. D {\bf106}, 114029 (2022); F. Feng, Y. Huang, Y. Jia,
W.-L. Sang, D.-S. Yang, and J.-Y. Zhang, Phys. Rev. D {\bf108},
L051501 (2023).
\bibitem{PDG} S. Navas et al. (Particle Data Group), Phys. Rev. D {\bf110}, 030001
(2024).
\bibitem{Azizi} K. Azizi, Y. Sarac, and H. Sundu, arXiv[hep-ph:2603.19891].
\bibitem{LHeC} P. Agostini et al. (LHeC Collaboration and FCC-he Study Group), J. Phys. G {\bf48}, 110501 (2021).
\bibitem{R26} F. G. Celiberto, Phys. Rev. D {\bf112}, 074041 (2025).
\bibitem{Moos} S.Mohammad Moosavi Nejad, Phys.Rev.D {\bf112}, 056020 (2025).
\bibitem{VSA1} G. T. Bodwin, E. Braaten, and G. P. Lepage, Phys.
Rev. D {\bf51}, 1125 (1995).
\bibitem{VSA2} M. A. Shifman, A. I. Vainshtein, and
V. I. Zakharov, Nucl. Phys. B {\bf147}, 385 (1979); F. J. Gilman
and M. B. Wise, Phys. Rev. D {\bf20}, 2392 (1979).
\bibitem{VSA3} E. J. Eichten and C. Quigg, Phys. Rev. D {\bf99}, 054025
(2019).
\bibitem{Block1} Martin M. Block, Loyal Durand and Douglas W. McKay, Phys.Rev.D
{\bf79}, 014031 (2009).
\bibitem{Block2} Martin M. Block, Loyal Durand, Phuoc Ha and Douglas W. McKay,
Phys.Rev.D {\bf83}, 054009 (2011).
\bibitem{Block3} Martin M. Block, Loyal Durand, Phuoc Ha and Douglas W. McKay,
Phys.Rev.D {\bf84}, 094010 (2011).
\bibitem{Block4} Martin M. Block, Loyal Durand, Phuoc Ha and Douglas W. McKay,
Phys.Rev.D {\bf88}, 014006 (2013).
\bibitem{BH1} G.R.Boroun and Phuoc Ha, Phys.Rev.D {\bf109}, 094037 (2024).
\bibitem{BR1} G.R.Boroun and B.Rezaei, Phys.Rev.D {\bf105}, 034002 (2022).
\bibitem{BR2} H.S.Nakhaei and G.R.Boroun, Phys.Rev.D {\bf112}, 054039 (2025).
\bibitem{BHLK} G.R. Boroun, Phuoc Ha , A.V. Kotikov, and A.V.
Lipatov, Phys. Lett. B {\bf878}, 140518 (2026).


\end{thebibliography}
\end{document}